\documentclass[10pt,twocolumn,letterpaper]{article}

\usepackage[pagenumbers]{cvpr} % To force page numbers, e.g. for an arXiv version
\usepackage{bm}
\DeclareMathOperator*{\argmin}{arg\,min}
\definecolor{cvprblue}{rgb}{0.21,0.49,0.74}
\usepackage[pagebackref,breaklinks,colorlinks,allcolors=cvprblue]{hyperref}
\usepackage{booktabs}
\usepackage{multirow}

\def\confName{CVPR}
\def\confYear{2027}

\title{Neural spectral-space-time model for dynamic compressive \\ hyperspectral imaging}

\author{Rawan Al Kubaisy \qquad Jazzlin Yee \qquad Kristina Monakhova\\
Cornell University\\
{\tt\small ra648@cornell.edu}
}

\begin{document}
\maketitle
\begin{abstract}
We propose a neural spectral-space-time model (NS$^2$TM) that jointly recovers a hyperspectral scene and its motion dynamics without paired training data. We test our method on a dual-camera hyperspectral imaging system that pairs sparse, high-resolution spectral samples with RGB guide images.  Our method learns a continuous neural representation using an implicit coordinate-based network to predict a full hyperspectral image or video from incomplete hyperspectral samples. Scene motion improves spectral sampling and boosts hyperspectral recovery over static scenes. With our continuous representation, we can query intermediate time-frames and spectral samples between measured frames. We validate our technique on hyperspectral datasets as well as a lab prototype dual-camera system. Our method improves hyperspectral recovery on both static and dynamic scenes, with 2$\times$ improvement in spectral similarity and 9dB improvement in PSNR on dynamic hyperspectral scenes over prior methods.
\end{abstract}    
\section{Introduction}
\label{sec:intro}

%Hyperspectral imaging has shown promising uses in various applications, including forensic science \cite{de2023hyperspectral, edelman2012hyperspectral,silva2014near}, biomedicine \cite{lu2014medical, yoon2022hyperspectral, calin2014hyperspectral,karim2023hyperspectral}, and agriculture, among others. In agriculture, obtaining hyperspectral information has been crucial in assessing plants' morphological and physiological health. Different information about plants health can be inferred from hyperspectral images. Nitrogen deficiency, for example, is a common issue that affects crops and plants and can lead to stagnant growth of vegetation. Hyperspectral imaging can detect nitrogen deficiency early before any symptoms are visible. Unmanned aerial vehicles (UAVs) in particular have proven to be useful when monitoring crop health. Hyperspectral images often contain hundreds to thousands of frequency bands, making hyperspectral data memory intensive. Data compression in data captured with UAVs is an essential step, since there is limited memory, limited compute, and slow data-transmission rates on board. 

Hyperspectral imaging, which captures tens to thousands of spectral bands for each spatial location, can measure unique spectral signatures of materials. As opposed to color imaging, which captures only three bands of light, capturing a high-resolution spectral signature unlocks new applications. For example, hyperspectral imaging can help plant pathologists detect disease before it is visible, and has promising uses in forensic science~\cite{de2023hyperspectral, edelman2012hyperspectral,silva2014near}, biomedicine~\cite{lu2014medical, yoon2022hyperspectral, calin2014hyperspectral,karim2023hyperspectral}, and agriculture~\cite{lu2020recent, dale2013hyperspectral,panda2025spectrum}. Despite its promise, hyperspectral imaging has a fundamental space-spectrum-time trade-off, and systems must sacrifice resolution in one domain for resolution in another.

\begin{figure*}[htbp]
\centering\includegraphics[width=\linewidth]{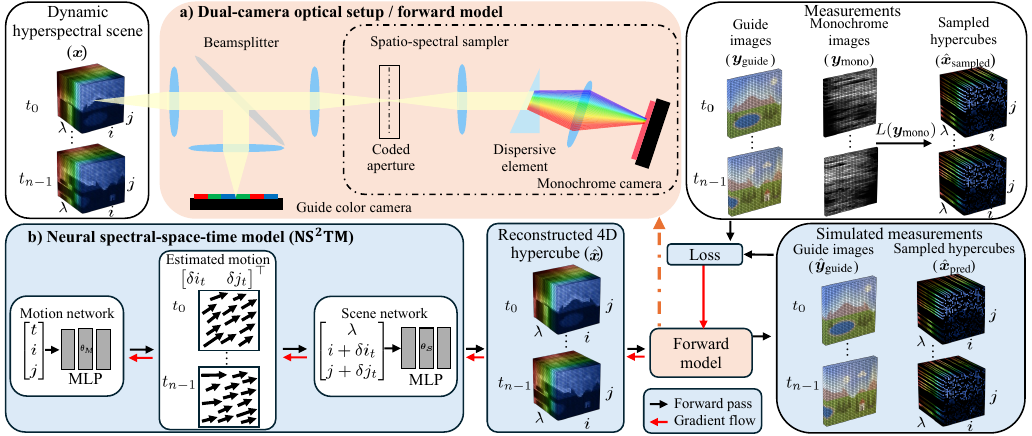}
\caption{\textbf{Overview}. (a) A dual-camera optical system measures high-resolution spectral samples at sparse spatial locations using a coded aperture, dispersive element, and a monochrome camera, and captures a color image with a guide RGB camera. (b) Our neural spectral-space-time model (NS$^2$TM) estimates a consistent hyperspectral scene and its associated motion dynamics. Training is self-supervised: we optimize the model by comparing real dual-camera measurements with predicted measurements generated by passing the recovered hypercube through a differentiable imaging forward model for both optical paths. }
\label{fig:overview}
\end{figure*}

A promising technique to push this space-spectrum-time trade-off is through a dual-camera hyperspectral system, which consists of a guide RGB camera and a spatio-spectral sampler, Fig.~\ref{fig:overview}(a). The \textit{guide RGB camera} provides high-resolution spatial samples, but averages the spectral dimension into three color channels. The \textit{spatio-spectral sampler} measures a high-resolution spectrum at a few sparse spatial locations, such as by spatially smearing the spectrum with a prism. These two sets of complementary information can be combined to estimate a high-resolution hyperspectral cube using learned priors or heuristic assumptions, such as spectral similarity based on similar patches in the guide image~\cite{saragadam2020sassi}. 

%Existing methods for combining dual-camera measurements have several limitations that limit their widespread applicability.
Learned priors require high-quality hyperspectral imaging or video datasets. While some hyperspectral datasets exist, they are usually small and have different numbers and spacings of spectral bands, limiting their generalization and utility on differing real hyperspectral cameras.  Patch similarity can break down in the presence of metamers -- different spectral signatures that map to the same RGB response in the guide camera. For example, a plant leaf may look uniformly green to the guide camera but have a different spectrum across the leaf in disease regions. A recent patch-similarity method, Super-pixelated Adaptive Spatio-Spectral Imaging (SASSI)~\cite{saragadam2020sassi} uses the previous guide image to choose the next frame's spectral sampling. A scene-adaptive method can improve performance, but is still vulnerable to metamers and requires specialized programmable optical hardware, limiting temporal resolution.

We propose a reconstruction method based on implicit neural representations to recover high-resolution dynamic hyperspectral scenes from subsampled dual-camera measurements. Our method, neural spectral-space-time model (NS$^2$TM), builds on recent work on neural space-time models (NSTM) for dynamic scientific imaging~\cite{cao2024neural} and extends it for hyperspectral imaging. Instead of using a learned prior or heuristic to recover a high-resolution hyperspectral cube, we learn a coordinate-based implicit network to jointly recover the continuous hyperspectral scene and its associated motion dynamics, Fig.~\ref{fig:overview}(b). Our approach requires neither paired training data nor specialized adaptive sampling, making it well-suited to a variety of different hyperspectral imaging systems and configurations. Concretely, our contributions are as follows:

%to for reconstructing dynamic hyperspectral scenes using a spatially sparse hypercube and a guide RGB image, both measurements we obtain from a dual-camera hyperspectral optical system. Our method uses a motion network to learn the motion of the contents of the scene and a scene network that learns the full hyperspectral information of the scene. The motion network is used to estimate the spatial shift of every pixel in the scene across different time frames, and the spectral network recovers unsampled locations of the hyperspectral cube. Our work's main contributions are as follows

\begin{itemize}
    \item We develop a neural spectral-space-time model for dynamic hyperspectral imaging. Our model jointly recovers a hyperspectral scene and its motion dynamics from subsampled dual-camera hyperspectral measurements without needing paired training data. 
    \item We show that our self-supervised method outperforms patch-similarity-based hyperspectral recovery methods on both static and dynamic scenes. Moreover, on dynamic scenes, we show that our method outperforms scene-adaptive methods while using a non-adaptive, static mask. 
    %\item Our model learns a continuous representation of the full hyperspectral dynamic scene with various resolutions using sparse spatial, spectral, and temporal measurements. We demonstrate our method's efficacy over simulated and measured results. 
    % \item Our method uses a fixed sampling mask, eliminating the need for the use of programmable coded aperture in the dual-camera systems. 
    \item We experimentally validate our method on a lab prototype dual-camera hyperspectral imager, showing results on both static and dynamic scenes, recovering hyperspectral scenes between 400-700~nm with a sampled spectral resolution of 10~nm. 
\end{itemize}

\section{Related work}
\label{sec:related_work}
 %Our work builds on advances in both compressive hyperspectral imaging and neural representations. We review these areas below.
\paragraph{Compressive hyperspectral imaging.}
Hyperspectral imaging measures spectral reflectance as a function of spatial position to build a 3D hypercube, $\bm x[i,j,\lambda]$. Traditional approaches scan one wavelength band at a time, such as with spectral filters~\cite{gat2000imaging}, or scan spatial positions while measuring full spectral samples for each spatial row (i.e., pushbroom)~\cite{green1998imaging}. These methods have good spatial-spectral resolution but poor time resolution due to scanning. Compressive hyperspectral imaging combines spectral and spatial information into one or several measurements. The most common approach uses a coded aperture and dispersive element to encode and spatially smear light across wavelength bands~\cite{wagadarikar2008single,gehm2007single, baek2017compact}. Others use random color masks~\cite{zhao2019hyperspectral}, diffusers~\cite{monakhova2020spectral}, defocus~\cite{foley2025spectral, aydin2026spectrum}, or diffractive optical elements~\cite{jeon2019compact} to spatially-spectrally encode light. Compressive hyperspectral imaging systems offer good temporal resolution but are underdetermined and rely on computational reconstruction. Heuristic, hand-crafted priors~\cite{ma2014acquisition,he2021fast, cao2011high,wang2015high} and data-driven, deep-learning-based priors~\cite {shi2018hscnn, cai2022mask, hu2022hdnet,cai2022mst, dong2023residual} can regularize these problems and estimate fully sampled hyperspectral cubes from compressive measurements. Dual-camera systems can simplify and improve hyperspectral recovery by providing complementary measurements to make the inverse problem less underdetermined~\cite{saragadam2020sassi, aydin2024hypercolorization}.

\paragraph{Compressed video-rate hyperspectral imaging.}
A number of recent methods target fast, video-rate hyperspectral imaging using custom hardware and optical components, such as single-pixel detectors \cite{xu2024compressive}, custom-fabricated filters \cite{yako2023video,lin2025spatiotemporal}, and high-speed cameras \cite{li2024spectratrack}. These methods attempt to recover a consistent 4D hypercube that is a function of time, $\bm x[i,j,\lambda, t]$. One exciting direction is a scene-adaptive hyperspectral imager, which uses the guide image from the previous time-step to determine the next spectral sampling mask based on similar RGB patches~\cite{saragadam2020sassi}. However, adaptive sampling requires active optical hardware, such as spatial light modulators and digital micro-mirror devices, which adds system complexity and loop latency. Our method builds on this approach, but uses fixed sampling to simplify the hardware requirements. We show that learning a continuous dynamic hyperspectral scene improves performance over adaptive, patch-based methods with a frame-based prior, providing a promising method for dynamic hyperspectral recovery in the absence of training data. %Our method could be broadly applicable to different video-rate hyperspectral imaging systems.

%SASSI \cite{saragadam2020sassi} is a video-rate hyperspectral system that uses a dual-camera optical setup, this makes SASSI's optical design more feasible compared to other works. SASSI's reconstruction algorithm relies on the system's ability to generate and display a scene-adaptive sampling mask per-frame. This feature limits the overall speed of the system and necessitates the use of a programmable coded aperture. Our system uses the dual-camera setup but we rely on the use of a fixed sampling mask, eliminating the bottleneck for the system's overall speed and reducing the computational cost of the system. Instead of relying on high-speed and specific optical components, our method uses a sparse time frames, a spatially sparse hypercube, and an RGB guide image to reconstruct a full dynamic scene using neural fields.  

\paragraph{Implicit neural representations.} Neural representations, known as \textit{neural fields}, replace discrete representations of geometry, such as pixels or voxel grids, with continuous, implicit, coordinate-based representations~\cite{sitzmann2020implicit}. These approaches were popularized for 3D scene reconstruction and novel-view synthesis from limited input views~\cite{mildenhall2021nerf}. Since then, they have been used in a variety of scientific imaging applications, such as for dynamic black hole reconstructions ~\cite{levis2022gravitationally,foschi2026video, feng2026dynamic}, microscopy~\cite{cao2024neural,cao2022dynamic}, imaging through scattering~\cite{feng2023neuws}, and video-rate ptychography~\cite{wang2026video}. In these settings, neural fields can regularize underdetermined inverse problems~\cite{feng2023neuws}. In hyperspectral imaging, neural fields have been used for 3D reconstructions~\cite{chen2024hyperspectral,ma2024hyperspectral}, compression~\cite{rezasoltani2024hyperspectral,shi2024hiner}, super-resolution~\cite{zhang2022implicit, chenphy}, and hyperspectral-multispectral image fusion~\cite{zhu2025mamba}. In our work, we take inspiration from dynamic scientific imaging with neural fields, particularly neural space-time models~\cite{cao2024neural}, and extend them to compressive hyperspectral imaging.

\section{Background}
\label{sec:background}
%\subsection{Dual-camera optical setup}
%\label{subsec:dualcamera}
In this section, we outline the imaging forward model for dual-camera hyperspectral imaging systems. We use a modified version of this physical forward model in Sec.~\ref{sec:method} to solve for a consistent spectral-space-time reconstruction from compressive hyperspectral measurements.

A dual-camera hyperspectral system splits incoming light into two optical paths using a beamsplitter. One path goes to the guide RGB camera, and one to the spatio-spectral sampler, Fig.~\ref{fig:overview}(a).  The guide RGB camera maps the continuous spectral power distribution entering the camera to a filtered intensity value at each pixel, $[i,j]$. We can model this as an element-wise product between the discretized hyperspectral scene, $\bm x[i,j;\lambda]$ and the Bayer filter spectral sensitivity functions, $\bm s_{\text{RGB}}[i,j;\lambda]$, summed over $\lambda$: 

% \begin{align}
%     \mathbf y[i,k] &=  \mathbf s[i,j] \cdot \mathbf x[i,j]\\
%     \mathbf{y}_{\text{guide}} &= A_{\text{guide}}\mathbf{x}
%     \label{eqn:yguide}
% \end{align}

\begin{equation}
   \bm y_{\text{guide}}[i,j] =  \sum_{\lambda}\bm s_{\text{RGB}}[i,j; \lambda] \cdot \bm x[i,j; \lambda].
\end{equation}

\noindent Combining this across pixels, we have the discrete forward model for the guide camera, $\bm{y}_{\text{guide}}= A_{\text{guide}}\bm{x}$, which maps $\bm x \in \mathbb{R}^N$ to $\bm y \in \mathbb{R}^M$, where $N=n_\text{pixels} \times d_\lambda$, $M=n_{\text{pixels}} \times 3$, and $n_\text{pixels}$ is the number of pixels on the sensor. 
Thus, the guide RGB camera projects incoming light from $d_\lambda$ spectral channels to a 3-dimensional color image, maintaining spatial resolution while reducing spectral resolution. 
%The guide RGB camera measures three spectral channels, whereas the input light has $d_\lambda$ spectral channels. 

%shows a schematic of a compressive dual-camera hyperspectral optical setup. There are two main optical paths in the system, the guide image optical path and the spatio-spectral sampler optical path. The beamsplitter splits the hyperspectral scene, $\mathbf{x}$, between the two optical paths. 
%All the lenses in system have the same focal length, meaning that we get a magnification of unity from all the 4F systems in our configuration. 

%In the guide image optical path, we project the hyperspectral scene, $\mathbf{x}$, onto the guide color camera. The guide image can be expressed with the following equation 

%\begin{equation}
%    \mathbf{y}_{\text{guide}}= A_{\text{guide}}\mathbf{x}
%    \label{eqn:yguide}
%\end{equation}

%where $\mathbf{y}_{\text{guide}}\in \mathbb{R}^{3\times p}$ is the color guide image, and $ A_{\text{guide}}  = \begin{bmatrix} R & G &B \end{bmatrix}^T\in \mathbb{R}^{3\times n}$, models the Bayer filter's response of the color camera, where $R,G, B\in \mathbb{R}^{1\times n}$ are the spectral filter response for the red, green, and blue filters in the color camera. $p$ is the number of pixels in the guide color camera and $n$ is the number of wavelengths at which the Bayer filter response is characterized.

The second optical path is the spatio-spectral sampler, which uses a monochrome camera, coded aperture, and a dispersive element to measure a high-resolution spectrum at sparse spatial positions.  Light from the scene first passes through a coded aperture. We can mathematically model this as a point-wise multiplication with transmission mask, $M[i,j]$, which blocks light in certain locations, and transmits light in others, 

\begin{equation}
    \bm x_{\text{sampled}}[i,j;\lambda] = M[i,j] \cdot \bm x[i,j; \lambda].
    \label{eqn:xsampled}
\end{equation} 

When the transmission mask is an ideal binary mask, $\bm {x}_{\text{sampled}}$ is a sparsely sampled hyperspectral scene. Next, the light passes through a dispersive element which shears the light across wavelengths with a wavelength-dependent shift, $\Delta i(\lambda)$. Finally, the light is measured by the monochrome camera with a spectral sensitivity function, $s_{\text{mono}}[\lambda]$ which is uniform across pixel locations. This maps the sparse hypercube into a 2D image, 

\begin{align}
    \bm {y}_{\text{mono}}[i,j] &= 
     \sum_\lambda  s_{\text{mono}}[\lambda] \cdot M[i,j] \cdot \bm {x}[i-\Delta i(\lambda),j;\lambda] \\
     &= \sum_\lambda s_{\text{mono}}[\lambda] \cdot \bm {x}_{\text{sampled}}[i-\Delta i(\lambda),j;\lambda] 
     \label{eq:spatio-spectral-forward}
\end{align}

\noindent We combine transmission, shearing, filtering, and summing across wavelengths into a discrete forward model, $\bm {y}_{\text{mono}}= A_{\text{mono}}\bm {x}$, which describes how the hyperspectral scene maps to a spectral-smear image on the monochrome camera's sensor.

Following SASSI~\cite{saragadam2020sassi}, we design our sampling mask, $M[i,j]$, with a minimum spacing to avoid spectral multiplexing, i.e., overlapping spectral smears. Every pixel in the monochrome camera's measurement maps to a specific sampled location and wavelength. In practice, the spectral smear may be spatially- and spectrally-varying, making it difficult to model explicitly. We use a calibration step that generates a function, $L(\cdot)$, to convert between the captured monochrome smear image and an estimate of the spatially-sparse hyperspectral cube, $\hat{\bm{x}}_{\text{sampled}} = L(\bm y_{\text{mono}})$. We use this estimated sparse hyperspectral cube in our reconstructions to avoid explicitly modeling the system's spectrally- and spatially-varying smear function. See Suppl. for calibration details.

\section{Method}
\label{sec:method}
%We introduce a neural spectral-space-time model to learn a continuous representation of dynamic hyperspectral scenes. 
We use neural fields to recover consistent dynamic, hyperspectral scenes from compressive measurements. First, we outline neural fields for static scenes, and then extend to dynamic hyperspectral scenes with our NS$^2$TM model. We outline dynamic scene reconstruction on both synthetic and real scenes with non-idealities. %Fig.~\ref{fig:overview}b shows an overview of our method. 

\subsection{Neural fields for static hyperspectral scenes}

Neural fields represent continuous signals using a neural network rather than a voxel grid. For a hyperspectral cube, rather than recovering a 3D voxel grid, we represent the scene with a neural network, such as a multi-layer perceptron (MLP). This neural network $f(\bm r; \theta)$, has learnable weights, $\theta$, and takes input coordinates, $\bm r=(i,j, \lambda)$.  Given some measurements, $\bm y$ and a forward model, $\bm A$, we fit the MLP weights to be consistent with the measurements at coordinates $\bm r$:

\begin{equation}
    \argmin_\theta \sum_{\bm r} \| \bm A(f(\bm r ; \theta)) - \bm y(\bm r)\|_2^2.
\end{equation}

Once the MLP weights are optimized, we can estimate the hyperspectral scene by querying the MLP at coordinates on a sampling grid, $\hat{\bm x} = f(\bm r; \theta)$. It is possible to query coordinates that are not in the grid or have never been seen during optimization. Optimizing the neural field is a self-supervised process that does not require paired data. Instead, network weights are fit to the measurements and forward model. An accurate forward model is critical for reconstruction. 

MLPs have a spectral bias issue and struggle to fit high-frequency information~\cite{pmlr-v97-rahaman19a, xu2019training}. Input coordinate encoding, such as sinusoidal positional encoding or a multi-resolution hash encoding, can help MLPs represent higher-frequency content~\cite {tancik2020fourier, muller2022instant}. We find that combining both input encoding schemes improves our hyperspectral reconstructions.

\subsection{Neural spectral-space-time model}

Next, we extend hyperspectral recovery to dynamic scenes. Rather than learning a single MLP that is a function of spatial, spectral, and temporal coordinates, $\bm r=(i,j, \lambda, t)$, we split the scene into two components: motion kernels at different time points and a time-independent hyperspectral scene. This structure was initially proposed in NSTM~\cite{cao2022dynamic} and exploits temporal redundancy in dynamic scenes. 

The motion MLP, $f_{\text{motion}}(\bm r, t; \theta_M)$ learns the dynamics of the scene, while the scene MLP, $f_{\text{scene}}(\bm r; \theta_S)$ learns a representation of the static hyperspectral scene. Since the motion MLP learns deformable motion dynamics, which we can represent as shifts in the coordinates, we can express the dynamic scene as:

\begin{align}
    \hat{\bm x}(\bm r, t) &=  \hat{\bm x}(\bm r+ \delta \bm r_t) \\
    &= \hat{\bm x}(\bm r + f_{\text{motion}}(\bm r, t,; \theta_M)) \\
    & = f_{\text{scene}}(\bm r + f_{\text{motion}}(\bm r, t,; \theta_M); \theta_S).
\end{align}

We use sinusoidal positional encoding, $\gamma_{\text{sin}}$, for the spectral coordinates and a multiresolution hash grid encoding, $\gamma_{\text{hash}}$, for the spatial and temporal coordinates (See Suppl. for details). In addition, we assume that all wavelengths in the scene have the same motion, and therefore only use the space-time dimensions as inputs to the motion network. The final expression for our motion estimate is:

\begin{equation}
    [\delta i , \delta j]  =  f_{\text{motion}}(\gamma_{\text{hash}}[i,j,t]^T; \theta_M),
\end{equation}

\noindent and the expression for our recovered dynamic hyperspectral scene is:
\begin{equation}
     \hat{\bm x}(\bm r, t; \theta_M; \theta_S) =  f_{\text{scene}}([\gamma_{\text{sin}}(\lambda), \gamma_{\text{hash}}(i+\delta i, j+\delta j)]^T; \theta_S).
\end{equation}

We can retrieve the hyperspectral scene at a given time point by querying the coordinate-based network with a grid of spatial and spectral coordinates. We could feed this estimate through our camera forward models to simulate the guide-camera measurement, $\hat{\bm y}_{\text{guide}} = A_{\text{guide}}\hat{\bm x}(\bm r, t; \theta_M; \theta_S) $, and the spatio-spectral-camera measurement, $\hat{\bm y}_{\text{mono}} = A_{\text{mono}}\hat{\bm x}(\bm r, t; \theta_M; \theta_S) $.

\subsection{Dynamic scene reconstruction}
\label{subsec:formod}
\begin{figure*}[htbp]
\centering\includegraphics[width=\linewidth]{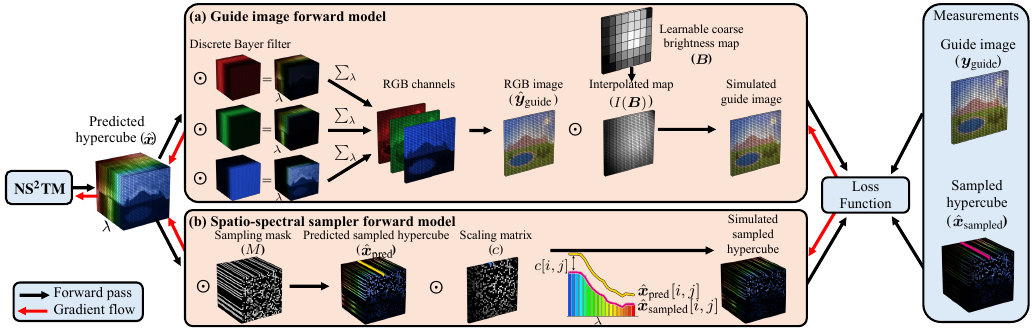}
\caption{\textbf{Differentiable forward model.} (a) The RGB guide-path includes a learnable brightness map to account for non-homogeneous illumination. (b) The spatio-spectral sampler path includes a scaling matrix, such that we can fit the shape of the spectra of sampled locations from the spatio-spectral sampler, but supervise the intensity of those locations on the guide image.  We compare the forward-model outputs with dual-camera measurements and backpropagate the loss to our NS$^2$TM.}
\label{fig:forward_model}
\end{figure*}

We optimize our NS$^2$TM weights to fit measurements from both the guide RGB camera and the spatio-spectral sampler. 
% \begin{equation}
%     \argmin_{\theta_M, \theta_S} \sum_{\bm r, t} \| \bm A(\hat{\bm x}(\bm r, t; \theta_M; \theta_S) ) - \bm y(\bm r)\|_2^2.
% \end{equation}
% \begin{equation}
% \begin{split}
% \argmin_{\theta_M, \theta_S} & \sum_{\bm r, t} \| \bm A_{\text{guide}}(\hat{\bm x}(\bm r, t; \theta_M; \theta_S) ) - \bm y_{\text{guide}}(\bm r)\|_2^2 \\
%    \quad + & \sum_{\bm r, t} \| \bm A_{\text{mono}}(\hat{\bm x}(\bm r, t; \theta_M; \theta_S) ) - \bm y_{\text{mono}}(\bm r)\|_2^2.
% \end{split}
% \end{equation}
Since we consider only non-overlapping spatio-spectral camera measurements, we directly convert spectral smear measurements into sparse hyperspectral cubes, $\hat{\bm x}_{\text{sampled}} = L(\bm y_{\text{mono}})$. We use the coded aperture's sparse-sampling transmission function, $M$, directly as the forward model (Eq.~\ref{eqn:xsampled}) rather than implementing the full spatio-spectral forward model (Eq.~\ref{eq:spatio-spectral-forward}). During optimization, we minimize the following objective function: 

\begin{equation}
\begin{split}
\argmin_{\theta_M, \theta_S} & \underbrace{\sum_{\bm r, t} \| \bm A_{\text{guide}}(\hat{\bm x}(\bm r, t; \theta_M; \theta_S) ) - \bm y_{\text{guide}}(\bm r)\|_2^2}_{\textbf{guide loss}, \mathcal{L}_{\text{guide}}} \\
   \quad + &  \lambda \underbrace{{\sum_{\bm r, t} \| \bm M(\hat{\bm x}(\bm r, t; \theta_M; \theta_S) ) - \hat{\bm x}_{\text{sampled}}(\bm r)\|_2^2}}_{\textbf{cube loss}, \mathcal{L}_{\text{cube}}},
\end{split}
\end{equation}

% \begin{equation}
% \mathcal{L}_{\text{guide}} =  \sum_{\bm r, t} \| \bm A_{\text{guide}}(\hat{\bm x}(\bm r, t; \theta_M; \theta_S) ) - \bm y_{\text{guide}}(\bm r)\|_2^2
% \end{equation}

% \begin{equation}
% \mathcal{L}_{\text{cube}} =  \sum_{\bm r, t} \| \bm M(\hat{\bm x}(\bm r, t; \theta_M; \theta_S) ) - \hat{\bm x}_{\text{sampled}}(\bm r)\|_2^2
% \end{equation}

% \begin{equation}
% \argmin_{\theta_M, \theta_S} (\mathcal{L}_{\text{guide}} + \lambda_{guide}\mathcal{L}_{\text{cube}})
% \end{equation}

\noindent which consists of a \textbf{guide-loss}, $\mathcal{L}_{\text{guide}}$, which ensures that the predicted RGB image matches the real RGB image, and a \textbf{cube-loss}, $\mathcal{L}_{\text{cube}}$, which ensures that the predicted spectrum matches the real spectral measurement at sampled locations. We use a tuning factor, $\lambda$, to control the relative weighting between losses during optimization. 

Both MLPs and forward models are fully differentiable, so we can compute the gradients for the scene and motion MLP weights, $\theta_S$ and $\theta_M$, through backpropagation and update them using gradient descent. At each step, we optimize the network weights so that our predicted measurements match the real measurements from the two cameras.  To accelerate training, we evaluate $\mathcal{L}_{\text{guide}}$ at a random set of pixels at every training step. In addition, we use coarse-to-fine tuning, i.e., coarse grids early in training and progressively finer grids as training continues, to avoid overfitting to scene contents before motion is recovered~\cite{cao2024neural}.

\subsection{Dynamic scene reconstruction on real data}
The reconstruction pipeline requires a few modifications to work on real experimental measurements: illumination estimation and a pixel-wise scale correction to account for non-idealities in the spatio-spectral sampler. 

Non-uniform scene illumination can cause an object moving across the frame to appear bright in some frames and dark in others. This creates issues in reconstruction (e.g., Fig.~\ref{fig:ablation}(b)), since the NS$^2$TM model tries to fit a consistent spectrum to a point that varies in brightness across frames.  To account for the brightness gradient from non-uniform illumination, we jointly estimate a coarse brightness map, $\bm B$, during reconstruction, Fig.~\ref{fig:forward_model}. We bilinearly interpolate this coarse map to a fine map, $ I(\bm B)$, which matches the measurement resolution. Here $I(\cdot)$ represents bilinear interpolation. This changes our guide loss to:

\begin{equation}
   \argmin_{\theta_M, \theta_S, \bm B}  \underbrace{\sum_{\bm r, t} \| I(\bm B(\bm r)) \cdot \bm A_{\text{guide}}(\hat{\bm x}(\bm r, t; \theta_M; \theta_S) ) - \bm y_{\text{guide}}(\bm r)\|_2^2}_{ \mathcal{L}_{\text{guide, real}}} \\
   \label{eq:guide, real}
\end{equation}

\noindent where the interpolated brightness map point-wise multiplies the simulated guide image before comparing with the real guide measurement. The coarse brightness map, $\bm B$ is a matrix that is fit to the data during optimization. With this correction, the scene and motion network can learn a consistent hypercube that is unaffected by illumination variation across the dynamic scene. 

A perfect spatio-spectral sampler maps one spatial point in the scene to a line on the sensor, where points along the line represent intensities across wavelengths. This gives one-to-one mappings from the spectrally smeared lines to the recovered discrete, subsampled hypercube. In a real system, these spectral smears are not perfect lines, and our estimated subsampled hypercube, $\hat{\bm{x}}_{\text{sampled}} = L_{\text{real}}(\bm y_{\text{mono}})$, has a spatially-varying intensity. If we render an RGB value from the subsampled hypercube, the intensity does not match the guide image, and a global offset does not fix it. Instead, we propose to match the shape of the spectra at each location without matching the intensity; that is, we fit the intensity of the hypercube based on the guide image, and use the spatio-spectral sampler measurement only to match the spectral shape of the reconstruction. 
%In a real system, these spectral smears are not perfect lines: prism and lens non-idealities blur and tilt them differently across the sensor, causing spatially varying behavior. We account for some of these effects through calibration, resulting in a function, $L_{\text{real}}(\cdot)$, which maps the measurement to an estimate of the spatially-sampled hypercube, $\hat{\bm{x}}_{\text{sampled}} = L_{\text{real}}(\bm y_{\text{mono}})$. However, this calibration is imperfect. If we render an RGB value from the subsampled hypercube, the intensity does not match the guide image, and a global offset does not fix it. Instead, we propose to match the shape of the spectra at each location without matching the intensity; that is, we fit the intensity of the hypercube based on the guide image, and use the spatio-spectral sampler only to match the spectral shape. 

To do this, we modify the loss function such that we fit the sampled spectra only up to a pixel-wise multiplicative scaling, $\bm c[i,j]$. We call this the \textbf{shape-only} loss:

\begin{equation}
    \argmin_{\theta_M, \theta_S}  \underbrace{\sum_{\bm r, t} \| c(\bm r) \cdot \bm M(\hat{\bm x}(\bm r, t; \theta_M; \theta_S) ) - \hat{\bm x}_{\text{sampled}}(\bm r)\|_2^2}_{ \mathcal{L}_{\text{cube, real}}} \\
       \label{eq:cube, real}
\end{equation}

To determine the value of this pixel-wise scaling, we solve a least-squares problem: in each sampled spatial location in the hypercube, the predicted spectrum multiplied by a scalar value $c[i,j]$, should match the measured spectrum: 

\begin{equation}
    \min_c\|\hat{\bm x}_{\text{sampled}}[i,j] - c[i,j]  \hat{\bm x}_\text{pred}[i,j] \|_2^2.
\end{equation}

This least squares problem has the closed-form solution:
\begin{equation}
    c[i,j] = \frac{\hat{\bm x}_{\text{sampled}}[i,j]^T \hat{\bm x}_\text{pred}[i,j] }{\| \hat{\bm x}_\text{pred}[i,j]\|_2^2 },
\end{equation}

\noindent which is the dot product between the two spectra divided by the magnitude of the predicted spectrum. This lets us fit the shape of the spectra without worrying about intensity differences across the field of view. We point-wise multiply this correction term with our predicted spectra in our loss function, leading to a scale-invariant loss in Eq.~\ref{eq:cube, real}. During optimization, instead of choosing only random spatial input coordinates, we also use the coordinates of all sampled locations in the transmission matrix $M$ to minimize $\mathcal{L}_{\text{guide}}$. We do this to supervise the hypercube's intensity at the sampled coordinates on the RGB guide image.

Lastly, to account for noise in the measured spectral samples, we use a total-variation prior on the spectral dimension, $\mathcal{L}_{\text{reg}}$, to ensure smoothness between adjacent reconstructed wavelength bands. Our final loss function combines the modified guide, shape-only cube, and total variation losses $\mathcal{L}_{\text{reg}}$.

\section{Results}
We evaluate our NS$^2$TM model on both synthetic scenes from standard hyperspectral datasets and real measurements from a lab prototype dual-camera system. We compare against the existing state-of-the-art method, SASSI, which uses patch similarity and a pretrained neural network to reconstruct full hyperspectral scenes. We show improved reconstruction performance, particularly for dynamic scenes.  See Suppl. for training and experimental prototype details.
\begin{figure}
\centering\includegraphics[width=\linewidth]{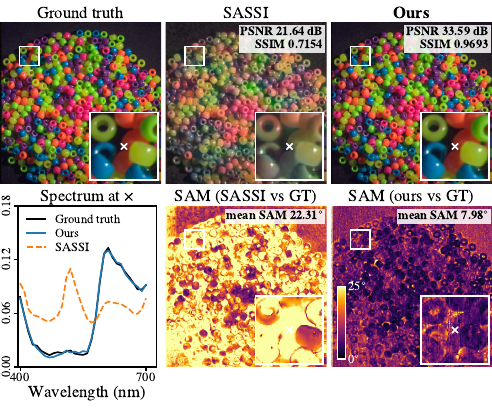}

  \caption{\textbf{Example reconstruction on synthetic data.} On a scene from the CAVE dataset with complex details, our method outperforms SASSI and has better spectral similarity (SAM) with the ground truth. }
  \label{fig:static_dataset}
\end{figure}

\begin{table}[t]
  \centering
  \caption{\textbf{Quantitative results:} across datasets on static scenes and 10 synthetic dynamic video scenes from ICVL (mean $\pm$ std).}
  \label{tab:datasets}
  \footnotesize
  \setlength{\tabcolsep}{3pt}
  \begin{tabular}{@{}lcccc@{}}
    \toprule
    Dataset & Method & PSNR$\uparrow$ & SSIM$\uparrow$ & SAM$\downarrow$ \\
    \midrule
    \multirow{2}{*}{ICVL}  & SASSI & $37.85 \pm 1.82$ & $\mathbf{0.978 \pm 0.009}$ & $2.06 \pm 0.79$ \\
                           & Ours & $\mathbf{41.58 \pm 3.29}$ & $0.970 \pm 0.012$ & $\mathbf{1.61 \pm 0.51}$ \\
    \midrule
    \multirow{2}{*}{CAVE}  & SASSI & $33.02 \pm 3.89$ & $0.918 \pm 0.047$ & $11.76 \pm 4.53$ \\
                           & Ours & $\mathbf{38.75 \pm 3.28}$ & $\mathbf{0.976 \pm 0.012}$ & $\mathbf{6.79 \pm 1.78}$ \\
    \midrule
    \multirow{2}{*}{KAIST} & SASSI & $37.67 \pm 2.20$ & $0.961 \pm 0.012$ & $7.17 \pm 1.33$ \\
                           & Ours & $\mathbf{38.42 \pm 2.19}$ & $\mathbf{0.963 \pm 0.018}$ & $\mathbf{5.67 \pm 1.37}$ \\
    \midrule
    \multirow{2}{*}{Dynamic}
    & SASSI & $36.28{\pm}2.60$ & $0.970{\pm}0.009$ & $2.25{\pm}0.76$ \\
    % SASSI (super-pixel)   & $41.10{\pm}3.48$ & $0.985{\pm}0.007$ & $1.54{\pm}0.39$ \\
    % SASSI (guided filter) & $43.24{\pm}4.44$ & $0.991{\pm}0.005$ & $1.01{\pm}0.26$ \\
    & Ours & $\mathbf{45.34{\pm}2.87}$ & $\mathbf{0.990{\pm}0.004}$ & $\mathbf{1.01{\pm}0.29}$ \\
    \bottomrule
  \end{tabular}
\end{table}
\begin{figure*}
\centering\includegraphics[width=.95\linewidth]{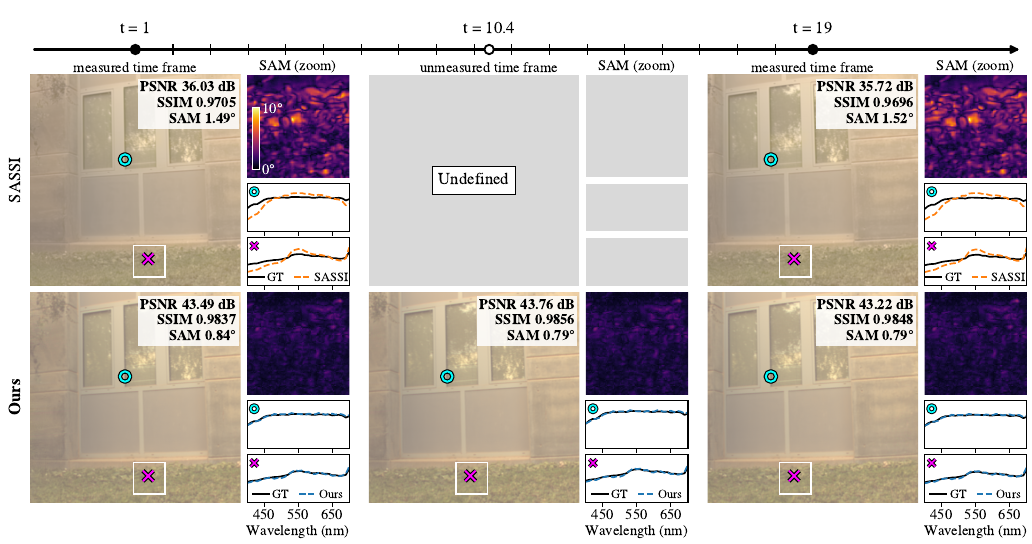}

  \caption{\textbf{Example dynamic scene reconstruction on synthetic data}. Our model outperforms SASSI for the measured time frames and has better spectral similarity to the ground truth. Because we learn a continuous representation of the scene, we can query the model in-between measured frames (middle image).}
  \label{fig:dynamic_scene}
\end{figure*}

\begin{figure}

\centering\includegraphics[width=\linewidth]{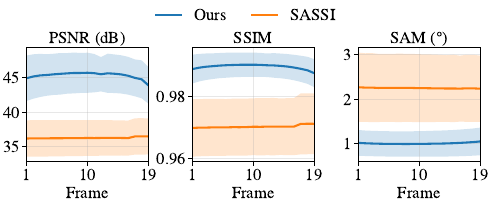}

  \caption{\textbf{Dynamic scene metrics across frames}. Our method outperforms SASSI on all the metrics across the 20-frame video.}
  \label{fig:dynamic_metrics}
%  \vspace{-.5cm}
\end{figure}

\subsection{Simulation results}
We evaluate our reconstruction method for static and dynamic scenes on three different standard hyperspectral datasets: ICVL~\cite{arad2016sparse}, CAVE~\cite{yasuma2010generalized}, and KAIST~\cite{choi2017high}. Each dataset contains hyperspectral cubes with 31 wavelength bands ranging from 400 to 700~nm. We evaluate reconstruction performance using two image-quality metrics, PSNR and SSIM, as well as the spectral angle mapper (SAM)~\cite{kruse1993spectral}, a spectral similarity metric.

% \subsubsection{Simulation forward model}

\subsubsection{Static scenes}
We first evaluate our method on static datasets. We simulate dual-camera measurements using the datasets' hypercubes, then recover a static neural field by querying our NS$^2$TM model at a single time coordinate. Tab.~\ref{tab:datasets} summarizes our method's performance on simulated static scenes across datasets. Compared to SASSI, our method achieves higher PSNR and better spectral similarity across datasets.  We note that this evaluation does not unlock our method's full potential, since we use only a single measurement without motion dynamics. However, even on static scenes, a neural field often outperforms SASSI. 

Figure.~\ref{fig:static_dataset} shows a sample recovered scene, with more scenes available in the Suppl. Our method generally outperforms SASSI and has better spectral similarity. This is especially evident in complex, high-frequency scenes, such as small beads (Fig.~\ref{fig:static_dataset}). In complex scenes and scenes with metamers, SASSI's patch similarity assumption breaks down, degrading performance. In contrast, ours predicts the beads' colors and spectra more accurately. Neural fields learn a continuous representation that best fits the data, rather than relying on similarity between pre-segmented patches. This improves performance on complex, high-frequency scenes.

\subsubsection{Dynamic scenes}

We synthetically generate dynamic scenes by using a $600\times600$-pixel crops of each scene in the ICVL dataset. We then shift the cropped scenes by 10 pixels to generate a 20-frame dynamic scene. We generate 10 different dynamic scenes from the ICVL dataset with 20 frames. We compare our method with SASSI's video-rate reconstruction pipeline.

Table~\ref{tab:datasets}(dynamic) shows the average performance of our method vs. SASSI across the ten dynamic scenes. Because SASSI's video-rate reconstruction approach relies on the previous frame's guide image to generate the current frame's scene-adaptive mask, we can evaluate SASSI reconstruction only starting from the second frame. Thus, we average across the nineteen frames and across all ten dynamic scenes. Our approach significantly outperforms SASSI on all three metrics, with a 2$\times$ improvement in spectral similarity and 9dB improvement in PSNR. Rather than processing each frame individually, our approach learns a unified dynamic representation, so it can use information across all frames to improve reconstruction. 

Figure~\ref{fig:dynamic_metrics} plots the mean and standard deviation of the three metrics across frame number for the nineteen frames across all the generated dynamic scenes. The reconstruction metrics peaks in the middle frame for our method. Because of scene motion, middle frames have more spatio-spectral samples before content moves out of the field of view at the edges of the clip. This leads to slightly better reconstruction quality towards the middle frames.

Figure~\ref{fig:dynamic_scene} shows an example of a dynamic scene reconstruction with both our method and SASSI's video-rate reconstruction approach. In addition to better reconstruction performance, our approach can query intermediate, unmeasured frames because of our learned, continuous representation of the dynamic scene. SASSI, which operates on a discrete voxel grid, cannot predict unsampled frames. Our approach accurately reconstructs the spectral profile at different points, even for unmeasured time frames.

\subsection{Experimental results}

% \subsubsection{Static scene}
% \begin{figure}

% \centering\includegraphics[width=\linewidth]{figures/static_meas_1.pdf}

%   \caption{Experimental result of static scene reconstruction}
%   \label{fig:short}
% \end{figure}

% \subsubsection{Dynamic scene}
\begin{figure}[t]
    \centering
    \includegraphics[width=\columnwidth]{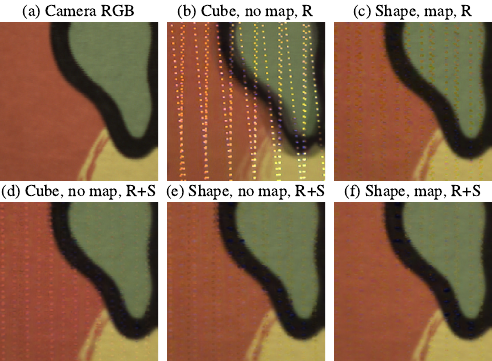}
    \caption{\textbf{Ablation on real data}. (a) Camera RGB, followed by reconstructions (b)--(f). Legend: 
    \emph{Cube}: cube loss, $\mathcal{L}_{\text{cube}}$; \emph{Shape}: shape-only loss, $\mathcal{L}_{\text{cube, real}}$;
    \emph{map}/\emph{no map}: with/without the brightness map, $I(B(r))$;
    R: $\mathcal{L}_{\text{guide}}$ on random set of pixels; R+S: $\mathcal{L}_{\text{guide}}$ on random set of pixels and at sampled locations.}
    \label{fig:ablation}
\end{figure}
\begin{figure}

\centering\includegraphics[width=\linewidth]{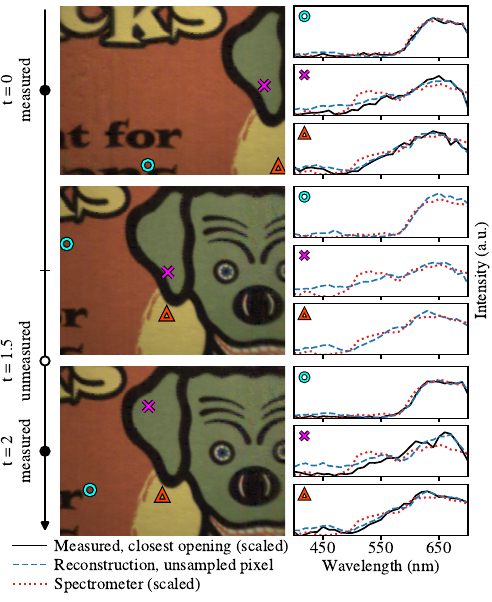}

  \caption{\textbf{Real dynamic scene result}. We use our NS$^2$TM model to recover a hyperspectral scene from dual-camera measurements of a moving object. We visualize the recovered hypercube at two measured and one unmeasured time points, plotting the rendered RGB image (gamma corrected) and spectra at several points. We take spectrometer measurements at several points as ground truth.}
  \label{fig:dynamic_meas}
\end{figure}

% \begin{figure}

% \centering\includegraphics[width=\linewidth]{figures/dynamic_meas_spectrometer.pdf}

%   \caption{Reconstruction result of hyperspectral dynamic scene using our reconstruction method. We show the rendered hypercube of each scene and three separate points on the scene. We plot the spectrometer measurements of these points as a way to assess the accuracy of both our compressive hyperspectral system and reconstruction method}
%   \label{fig:dynamic_meas}
% \end{figure}

We ablate our dynamic reconstruction model on real data to evaluate the effects of our illumination correction (Eq.~\ref{eq:guide, real}), shape-only loss (Eq.~\ref{eq:cube, real}), and pixel-set choice when evaluating $\mathcal{L}_{\text{guide}}$. Since we do not have ground truth for our real results, we show qualitative results on a rendered RGB image from our hyperspectral reconstruction. Fig.~\ref{fig:ablation} shows results with and without the shape-only loss (\textit{Shape}) and illumination correction with a learned brightness map (\textit{map}). In addition, we show the effects of using random spatial pixels vs. a combination of random and sampled pixels on the guide-loss during training (R+S). Our proposed method, Fig.~\ref{fig:ablation}(f), combines the shape-only loss, brightness map, and R+S sampling to achieve the best reconstruction and avoid patchy artifacts.

Next, we recover a dynamic hyperspectral scene from our lab prototype dynamic camera, Fig.~\ref{fig:dynamic_meas}. For visualization, we render the recovered dynamic hyperspectral scene as an RGB image (left) at different time points, along with spectral line profiles at several points in the scene (right). The top and bottom reconstructions are for a measured time frame, and the middle one is for an unmeasured time frame. We show the spectral profiles of three points in each time frame, along with the closest measured spectral profile and the ground-truth spectrum acquired with a spectrometer. We observe that the spectral profiles of the unmeasured time frame points match the spectral shape of points on the measured frames. In addition, although the measured spectral curves are noisy, our reconstruction produces smooth spectral curves due to implicit and explicit regularization.  

Since SASSI uses scene-adaptive sampling that relies on the previous frame when reconstructing dynamic scenes, we cannot capture a real scene with the same exact motion dynamics for direct comparison.

\section{Discussion and Conclusion}

We presented NS$^2$TM, a coordinate-based neural network approach to recover a hyperspectral scene and its motion dynamics. Our approach recovers a temporally consistent continuous representation from sparse spatio-spectral measurements and RGB guide images. On synthetic scenes, our method outperforms SASSI, an adaptive patch-based method, without using adaptive sampling. Dropping adaptive sampling  could dramatically simplify hardware and reduce capture latency, since we can use a fixed coded aperture instead of a programmable mask. We provide experimental validation on a lab-prototype dual-camera hyperspectral imager, showing temporally consistent, hyperspectral recovery with 10nm spectral resolution. Our approach does not require training data and could be used with other types of compressive hyperspectral imagers, providing a promising framework for dynamic hyperspectral recovery. 

%Our approach provides a promising framework for dynamic compressive hyperspectral recovery, and since it does not require paired data, could be used on other types of compressive hyperspectral systems with differentiable and well-characterized forward models. 

Limitations of our approach include assumptions on motion dynamics and the need for a well-characterized forward model. Our approach inherits NSTM's~\cite{cao2022dynamic} smoothly varying motion constraint. We assume a time-independent hyperspectral scene that can be warped by the motion MLP. This assumption can break down for complex motion. In addition, our self-supervised method needs a well-calibrated, differentiable forward model. Nonlinearities and spatially varying behavior, such as field-varying aberrations, can be hard to model. We address model mismatch with a shape-only loss, but a more sophisticated forward model that accounts for spatially varying blur and dispersion could further improve reconstruction performance. 
%We showed the efficacy of our approach on synthetic and real data compared to the state-of-the-art video-rate reconstruction method for compressive hyperspectral imaging, SASSI. We showed that our model, NS$^2$TM, is capable of accurately reconstructing scenes with panning motion. Possible future work can include extending NS$^2$TM to scene reconstruction with a wider range of dynamic motions and to scenes with objects moving in different directions. 

\section{LLM usage statement}
We used LLM tools (claude) to edit and refine code, and to visualize experiment results and figures. We thoroughly verified all content created by LLM tools.

% \input{sec/4_5_implementation}

% \input{sec/2_formatting}
% \input{sec/3_finalcopy}


{
    \small
    \bibliographystyle{ieeenat_fullname}
    \bibliography{main}
}

\clearpage
\setcounter{page}{1}
\maketitlesupplementary

% \section{Abstract}
This document provides supplementary materials to the \textit{Neural spectral-space-time model for dynamic hyperspectral imaging} paper. We provide implementation details and additional visualizations on static and dynamic scenes.

\section{Implementation}
\label{sec:implementation}
\subsection{Synthetic data generation} 

For synthetic data, we use hypercubes from standard hyperspectral datasets. We generate pairs of synthetic RGB guide images, $\bm{y}_\text{guide}$, and spatially sparse hypercubes, $\bm{x}_\text{sampled}$ from the datasets' ground truth hyperspectral scenes, $\bm{x}$. We detail our method for generating both of these simulated measurements and note that this is the same forward model that we use to train NS$^2$TM for synthetic data. 

To simulate an RGB guide image, we first convert each hyperspectral scene, $\bm{x}$, to the CIE XYZ color space, and then to an RGB image. We can model this as an element-wise product between the discretized hyperspectral scene, $\bm x[i,j;\lambda]$ and CIE color matching functions, $\bm s_{\text{x}}[\lambda]$, $\bm s_{\text{y}}[\lambda]$, and $\bm s_{\text{z}}[\lambda]$ summed over $\lambda$:

% \begin{align}
%     \mathbf y[i,k] &=  \mathbf s[i,j] \cdot \mathbf x[i,j]\\
%     \mathbf{y}_{\text{guide}} &= A_{\text{guide}}\mathbf{x}
%     \label{eqn:yguide}
% \end{align}

\begin{align}
    &\bm{y}_{\text{xyz}}[i,j,0] = \sum_{\lambda}\bm s_{\text{x}}[\lambda] \cdot \bm x[i,j; \lambda]\\
    &\bm{y}_{\text{xyz}}[i,j,1] = \sum_{\lambda}\bm s_{\text{y}}[\lambda] \cdot \bm x[i,j; \lambda]\\
    &\bm{y}_{\text{xyz}}[i,j,2] = \sum_{\lambda}\bm s_{\text{z}}[\lambda] \cdot \bm x[i,j; \lambda].
\end{align}

We then convert the XYZ image representation, $\bm{y}_{\text{xyz}}$, to an RGB image, $\bm{y}_{\text{guide}}$~\cite{magnusson2020creating}. This can be mathematically expressed with the following equation:

% \begin{align}
%     &\bm{y}_{\text{guide}}[i,j,0] = H x[i,j]\\
%     &\bm{y}_{\text{guide}}[i,j,1] = H y[i,j]\\
%     &\bm{y}_{\text{guide}}[i,j,2] = H z[i,j]
% \end{align}
\begin{equation}
    \bm{y}_{\text{guide}}[i,j] = H \bm{y}_{xyz}[i,j],
\end{equation}

\noindent where $\bm{y}_{\text{xyz}}[i,j]$ is the XYZ representation of the hyperspectral scene at a specific point, $\bm{x}[i,j,:]$, and $H$ is a matrix mapping the XYZ CIE color space to the RGB space, defined as

\begin{equation}
    H = \begin{bmatrix}
        3.2406& -1.5372 &-0.4986\\-0.9689 & 1.8758 &0.0415\\0.0558 & -0.2040 & 1.0570
    \end{bmatrix}.
\end{equation}

We observe that the color space conversions are fully differentiable linear operations that can be used in the training. We omit gamma correction in the RGB guide image generation to ensure numerically stable gradients for dark pixels. 

To generate the sampled hypercube, $\bm{x}_{\text{sampled}}$, we element-wise multiply the transmission matrix, $M$, by ground truth hypercube, $\bm{x}$. This can be expressed as: $\bm{x}_{\text{sampled}} =M \odot \bm{x}$. We do not require the shape-only loss for synthetic data, since our forward model is perfectly known.

We use the same steps in our forward model to generate the predicted guide image $\hat{\bm{y}}_{\text{guide}}$ and predicted sampled hypercube, $\hat{\bm{x}}_{\text{sampled}}$ that we use to train our NS$^2$TM.

\subsection{Optimization}

We implement the neural spectral-space-time model (NS$^2$TM) in tiny-cuda-nn and PyTorch. We use the ADAM optimizer with the following parameters: $\beta_1 = 0.9$, $\beta_2 = 0.999$, $\epsilon= 1e-15$, and no weight decay. For the scene network, we use a learning rate that has a cosine decay from $2\mathrm{e}{-4}$ to $1\mathrm{e}{-5}$, and a learning rate that exponentially decays from $1\mathrm{e}{-4}$ to $1\mathrm{e}{-5}$ for the motion network over the total number of iterations. For our real experiments, we use 4800 iterations and for our synthetic data experiments, we use 2400 iterations. For the scene network, we use an MLP with 4 hidden layers that is 128 neurons wide. For the motion network, we use a small fully connected MLP with 2 hidden layers and 32 neurons.

% \subsection{Brightness map}

\begin{figure}
\centering\includegraphics[width=\linewidth]{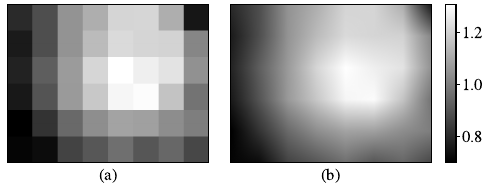}

  \caption{\textbf{Learned brightness map.} (a) Learned coarse brightness map, and (b) interpolated map for all pixel values. The colorbar shows relative brightness.}
  \label{fig:brightness_meas}
\end{figure}

To account for nonhomogeneous illumination in our real data experiment, we optimize for a 6 by 8 coarse brightness map, Fig.~\ref{fig:brightness_meas}(a). We then bilinearly interpolate for all pixel values in the scene, Fig.~\ref{fig:brightness_meas}(b). The brightness map has a learning rate of $1\mathrm{e}{-3}$ that declines to $1\mathrm{e}{-5}$ with a cosine decay over the total number of iterations. 

Our total loss function for synthetic data experiments uses different weights for the loss terms. The weights are: $10$ for the \textbf{cube-loss}, $\mathcal{L}_{\text{cube}}$, and $1$ for the \textbf{guide-loss}, $\mathcal{L}_{\text{guide}}$. For our real data experiments, we use four different weights. We use $1$ for our \textbf{guide-loss}, $\mathcal{L}_{\text{guide, real}}$, at the random set of pixels, and $10$ for the \textbf{guide-loss}, $\mathcal{L}_{\text{guide, real}}$, at the sampled locations. We also use $10$ for the \textbf{shape-only} loss, $\mathcal{L}_{\text{cube,real}}$ and $0.0159$ for the weight of the TV regularizer, $\mathcal{L}_{\text{reg}}$. 

\subsection{Input coordinate encoding} 

We use a combination of two types of input coordinate encoding in our model: sinusoidal positional encoding and a multiresolution hash grid. Sinusoidal positional encoding maps coordinates to a vector of sinusoidal features before passing them into the network
\begin{equation}
    \gamma_{\text{sin}}(\bm r) = [\sin(\bm r),\cos(\bm r), \cdots, \sin(2^{L-1}\bm r),\cos(2^{L-1}\bm r)] ^T,
    \label{eq:sinusoid}
\end{equation}
where $L$ here is the maximum number of frequencies represented by the positional encoding. While sinusoidal positioning encoding can be slow, multiresolution hash grids store learnable feature vectors in hash tables and can accelerate training~\cite{muller2022instant}. The multiresolution hash encoding can be represented by the following equation:
\begin{equation}
    \gamma_{\text{hash}}(\bm r) = [\gamma_0(\bm r), \gamma_1(\bm r), \cdots, \gamma_{N-1}(\bm r)] ^T,
    \label{eq:hash}
\end{equation}
where $\gamma_{\text{hash}}$ is the concatenation of the feature vectors from all $N$ levels of the multiresolution grid, and $\gamma_{\text{l}}$ is the feature vector obtained by interpolating the hashed grid features at level $l$. 

For the motion network's input coordinate encoding, We use a three-dimensional hash grid with 8 levels and 2 features per vector. Our scene network uses a combination of positional and multiresolution hash encoding. For spatial encoding, we use a learnable hash grid with 13 levels and with 2 features per level. For the spectral dimension, we use sinusoidal positional encoding with 16 as the maximum number of frequencies.

% The final loss function used in the real data experiments combines different loss functions with different weights. 

\subsection{Optical setup} 
\begin{figure}[htbp]
\centering\includegraphics[width=\linewidth]{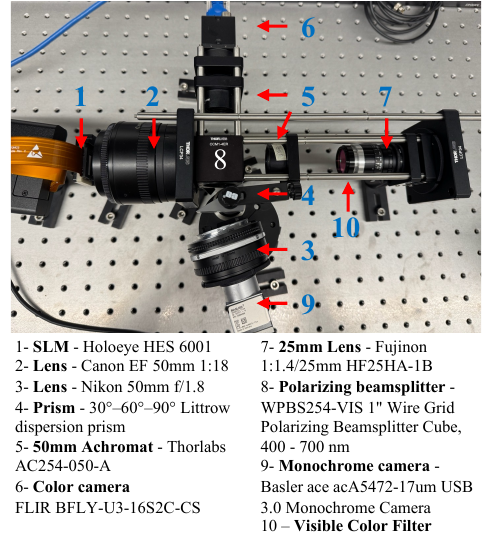}
\caption{\textbf{Lab prototype dual-camera system.} Our optical setup and list of components.}
\label{fig:opticalsetup}
\end{figure}
To test our method on real dynamic scenes, we build a lab prototype for the dual-camera hyperspectral optical setup, Fig.~\ref{fig:opticalsetup}. We use a polarizing beamsplitter to split light into the guide image optical path and the spatio-spectral sampler path. The color camera records the RGB guide image, $\bm{y}_{\text{guide}}$. To implement the coded aperture, we use an amplitude spatial light modulator (SLM) to display a fixed sampling mask. We use a $30^\circ$ prism as a dispersive element to spectrally smear light, which we then capture on the monochrome camera as a grayscale image, $\bm{y}_{\text{mono}}$. Figure~\ref{fig:opticalsetup} lists the components and part numbers used in the prototype system.
% During calibration, we fit the function $L(\cdot)$ to map the monochrome measurement to an estimate of the spatially sparse hyperspectral cube. We detail our background correction and calibration steps in the next section.

\subsection{Offset removal}
\begin{figure}[htbp]
\centering\includegraphics[width=0.85\linewidth]{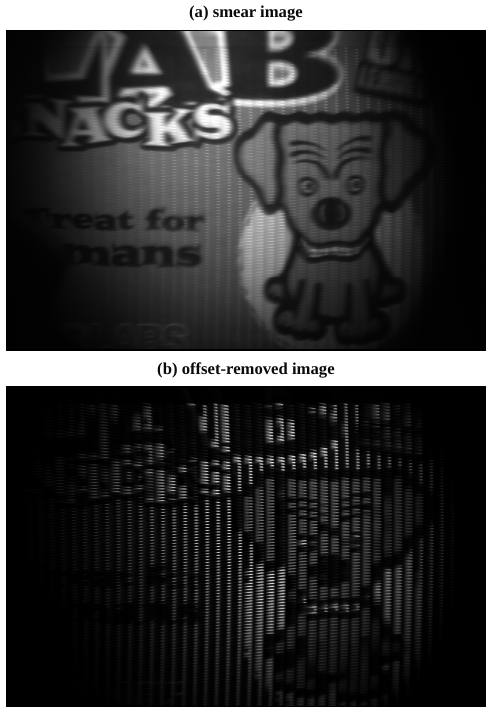}
\caption{\textbf{Offset removal.} (a) Raw Spatio-spectral measurements, $\bm{y}_{\text{mono}}$, showing an offset at non-sampled locations. (b) Measurement after offset removal.}
\label{fig:offset}
\end{figure}

The spatial light modulator (SLM) in our system has a finite contrast ratio. A pixel value of zero does not translate to a fully non-reflective pixel, leading to a spatio-spectral measurement that has an offset, Fig.~\ref{fig:offset}(a). We relate the ideal and real transmission mask of the spatio-spectral sampler as $M_{\text{real}}[i,j] = (1-\epsilon)M[i,j]_{\text{ideal}} + \epsilon$ where $\epsilon$ is a non-zero throughput of the SLM when a pixel is set to zero. When the mask should be zero, it will instead be non-zero and measure some of the background signal. To remove this offset, we capture a measurement with an all-zero mask and subtract that from our spatio-spectral measurement, $\bm{y}_{\text{mono}}$, Fig.~\ref{fig:offset}(b). Replacing an SLM with a digital micro-mirror device or static coded aperture mask could reduce this offset effect and eliminate the need for offset removal.

\subsection{Aberrations}
Figure.~\ref{fig:offset}(b) shows how the spectral smears are not perfect lines: prism and lens non-idealities blur and tilt them differently across the sensor, causing spatially varying behavior. This is particularly prominent on the edges of the field of view, resulting in more blurring of the spectral smears. We account for some of these effects through calibration, resulting in a function, $L_{\text{real}}(\cdot)$, which maps the measurement to an estimate of the spatially-sampled hypercube, $\hat{\bm{x}}_{\text{sampled}} = L_{\text{real}}(\bm y_{\text{mono}})$. We detail the calibration steps in the next section. 

\subsection{Calibration}
Our dual-camera system has three different coordinate systems: the color camera's coordinates, the monochrome camera's coordinates, and the SLM's coordinates. We need a careful mapping of all three coordinate systems to recover a consistent hyperspectral scene from real measurements. We calibrate both cameras' coordinates to the SLM coordinates, then reconstruct the hypercube on the SLM's coordinates. 

\subsubsection{Monochrome camera - SLM}
% \noindent \textbf{Monochrome camera - SLM} 
Since we capture spatio-spectral measurements with our monochrome camera, we want a function, $L_{\text{real}}$, that maps the spatio-spectral measurements on the monochrome camera, $\bm{y}_{\text{mono}}$, to a sparse hypercube on the SLM's coordinates, $\hat{\bm{x}}_{\text{sampled}}$. $L_{\text{real}}$ can be described with the steps detailed below.

\noindent \textbf{Graycode pixel-to-pixel mapping.} We use graycode pixel-to-pixel mapping, which is a technique used to map a camera's pixels to a projector's pixels. In our case, the camera is the monochrome camera and the projector is the SLM. Using a white surface as the imaging object, we display graycode patterns generated with the OpenCV library on the SLM and capture the corresponding images on the monochrome camera, $\bm{y}_{\text{graycode}}$~\cite{opencv_library}. We then decode the captures with the OpenCV function, \textit{getProjPix}, to get the camera-SLM correspondences. Because our setup uses a dispersive element, different wavelengths will have different pixel-to-pixel mappings. We therefore perform this step under three different laser illuminations: 450~nm, 532~nm, and 630~nm, to obtain three distinct maps.

\noindent \textbf{Pixel-to-pixel interpolation.} Since we want to capture hyperspectral images across the full visible wavelength range, we interpolate and extrapolate the pixel-to-pixel maps across that range. We model the relationship between the SLM's rows as a second-order polynomial in the wavelength, $\lambda$,
\begin{equation}
    SLM_{row_i} = a \lambda^2+b\lambda+c.
\end{equation}

Furthermore, we model the relationship between the SLM's columns as a second-order polynomial in the refractive index of the prism, $n(\lambda)$:
\begin{equation}
    SLM_{col_j} = dn(\lambda)^2 +en(\lambda)+f.
\end{equation}

We use the three measurements from the first step to solve the coefficients of the quadratic equations. This gives us the pixel-to-pixel mapping from the monochrome camera pixels to the SLM pixels for the wavelengths between 400-700~nm. 
\begin{figure}[htbp]
\centering\includegraphics[width=\linewidth]{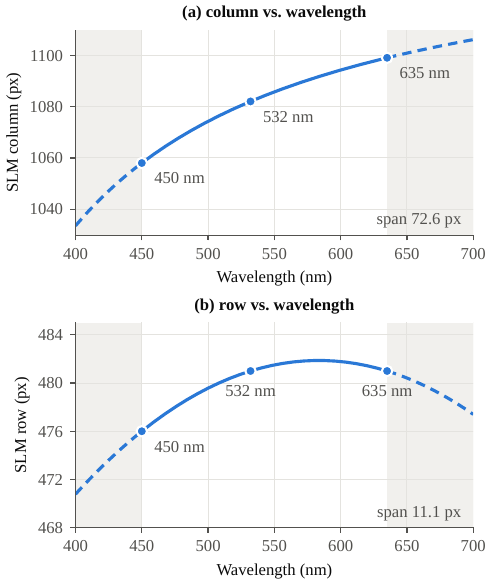}
\caption{\textbf{Spectral calibration.} Mapping between the center pixel on the monochrome camera to the SLM column~(a) and row~(b) pixels as a function of wavelength. The solid line shows interpolated values and the dashed line shows extrapolated values. }
\label{fig:slm_wavelength}
\end{figure}

\noindent \textbf{Reverse look-up table.} The pixel-to-pixel mapping from the previous step can map pixels to non-integer pixels on the SLM. We then have to interpolate to get the closest matching pixel on the SLM. If done ahead of time, this step can speed up the conversion of spatio-spectral measurements to a sparse hypercube. We therefore do the interpolation ahead of time and save the SLM-to-monochrome mapping to a lookup table, which we will call a reverse lookup table.

%  talk about the relationship between the rows and the columns 

% We first start by finding the mapping between monochrome and the 
% 2- interpolate and extrapolate for missing wavelengths -> we now have the pixel to pixel mapping from the monochrome camera to the SLM. 
% 3- reverse lookup table: In reality, 

% \noindent \textbf{Guide camera - SLM}
\subsubsection{Guide camera - SLM}

\noindent To map the guide image from the color camera's coordinates to the SLM coordinates, we use an indirect mapping method where we first find the mapping between the guide camera and the monochrome camera, and then use the monochrome-to-SLM mapping found in the previous calibration step to find the guide-to-SLM camera mapping. To find the guide-monochrome mapping, we use a checkerboard pattern, display an all-white mask on the SLM, and capture an image with the monochrome camera and the guide camera with under the illumination of a laser. We use a green 532~nm laser, but this step can be done with a different laser wavelength. We then capture an image of the checkerboard with both cameras and compute the homography transformation between the two cameras.

\section{Additional results}

\subsection{Static synthetic results}
\begin{figure*}[htbp]
\centering\includegraphics[width=\linewidth]{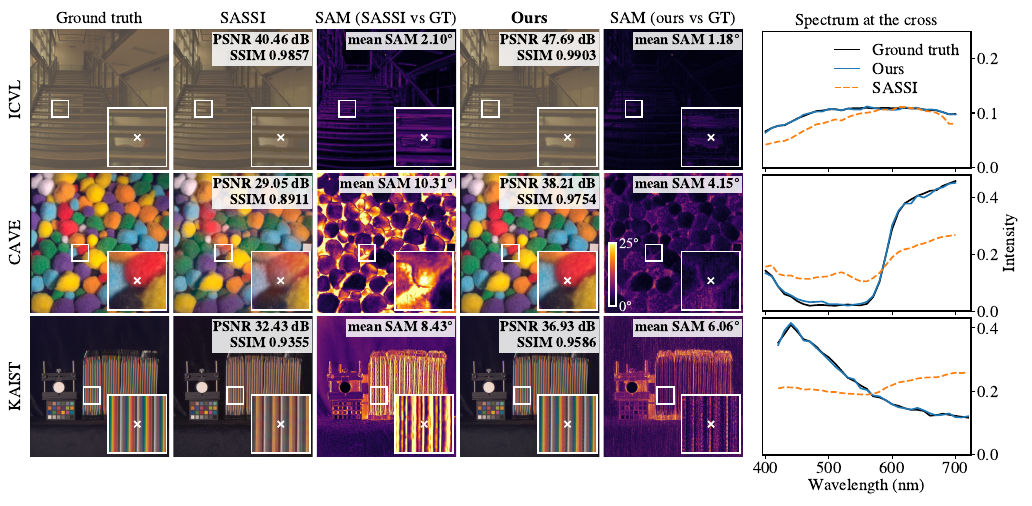}
\caption{\textbf{Additional reconstruction results on synthetic data.} On synthetic measurements from the ICVL~\cite{arad2016sparse}, CAVE~\cite{yasuma2010generalized}, and KAIST~\cite{choi2017high} datasets, our method outperforms SASSI and has better spectral similarity (SAM) with the ground truth.}
\label{fig:static_dataset}
\end{figure*}
Figure~\ref{fig:static_dataset} shows results of NS$^2$TM reconstruction with static scenes from three different datasets; ICVL~\cite{arad2016sparse}, CAVE~\cite{yasuma2010generalized}, and KAIST~\cite{choi2017high}. We observe that our method reconstructs complex scenes with high accuracy compared to SASSI. Image quality metrics and the average spectral similarity numbers (SAM) reflect the superior reconstruction quality of our method. Furthermore, compared to SASSI, our method reconstructs scenes with colors that are visually closer to the ground truth.

\subsection{Dynamic synthetic results}

\begin{figure*}[htbp]
\centering\includegraphics[width=\linewidth]{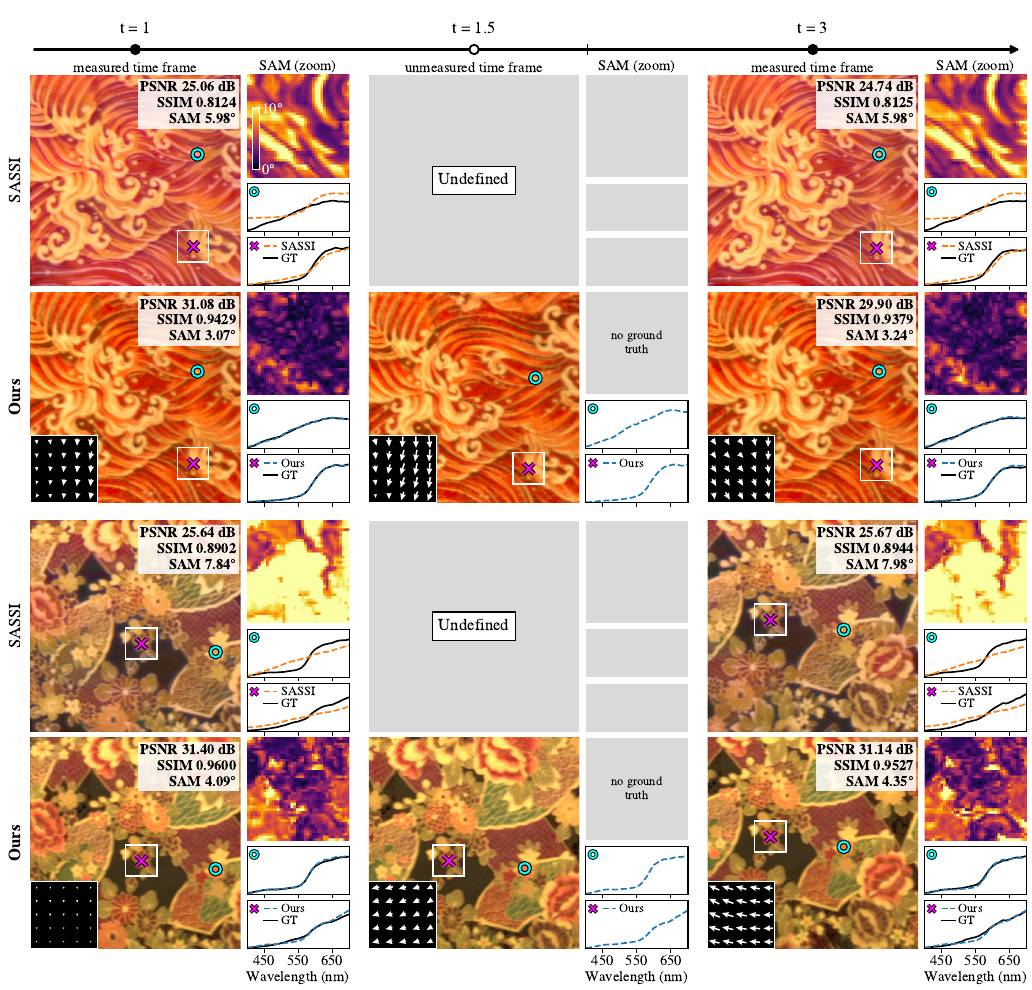}
\caption{\textbf{Additional dynamic scene reconstructions on synthetic data.} We show  reconstruction results on dynamic synthetic data from the DynaSpec dataset~\cite{Cai_2026_CVPR}. Our method has better spectral similarity than SASSI, can render unmeasured time-points (center column), and recovers motion vectors (bottom left) for each time-point to describe how the hyperspectral scene warps over time. }
\label{fig:dynamic_dataset}
\end{figure*}

We show several additional synthetic results with more complex scene motion. To simulate dynamic scenes, we use scenes from the DynaSpec dataset~\cite{Cai_2026_CVPR} with different types of motion. First we show two reconstruction results for textured cloth moving and warping across frames, Fig.~\ref{fig:dynamic_dataset}. Our method has better PSNR, SSIM, and SAM than SASSI on these scenes, and can query unmeasured frames. In addition, we automatically recover the motion vectors of the scene (bottom left). 

\begin{figure*}[htbp]
\centering\includegraphics[width=\linewidth]{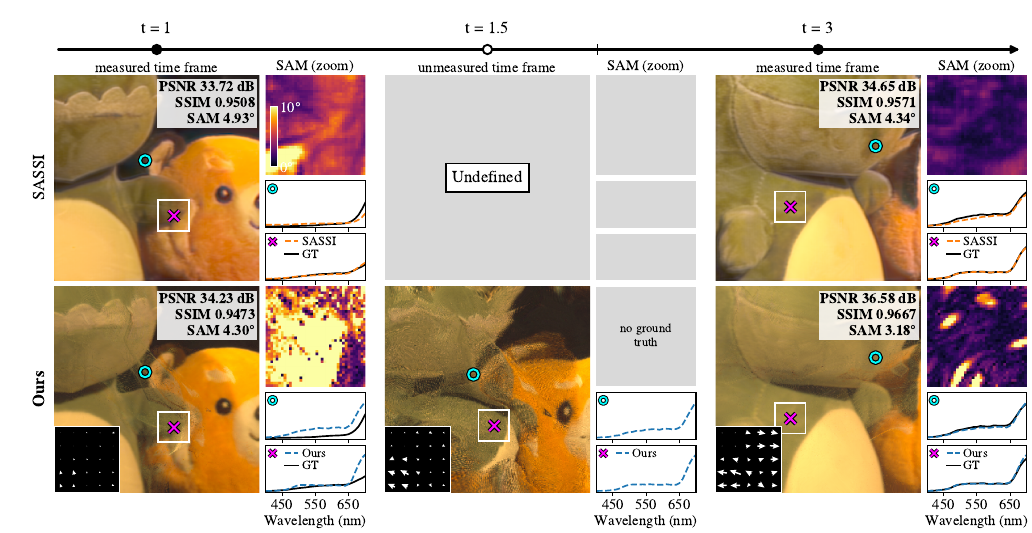}
\caption{\textbf{Failure example on complex motion.} Here we show a synthetic scene with rotation and occlusion from the DynaSpec dataset. Since our method learns to recover a static hyperspectral scene with deformable motion dynamics, we cannot handle all types of motion. Our reconstruction breaks down on the object edges where rotation and occlusion is most prevalent (see box insert with SAM, and spectral plots at the $o$- and $x$-markers). Despite this, we achieve better PSNR, SSIM, and SAM on average compared to SASSI.}
\label{fig:dynamic_failure}
\end{figure*}

Our method cannot handle complex motion, such as rotation. We also show a failure example on a scene in the dynaspec dataset that includes rotation and occlusion, Fig.~\ref{fig:dynamic_failure}. Our model recovers a time-independent scene that can be warped by the motion MLP. However, this example includes toys that rotate and overlap, which cannot be described by our motion MLP. Our model struggles in these regions. Despite this, on average, our method has better PSNR, SSIM, and SAM than SASSI across the entire frame, but struggles in regions where we have occlusion and non-deformable motion. We show zoom-ins of these problematic regions in Fig.~\ref{fig:dynamic_failure}.

\subsection{Dynamic real results}
\begin{figure*}[htbp]
\centering\includegraphics[width=\linewidth]{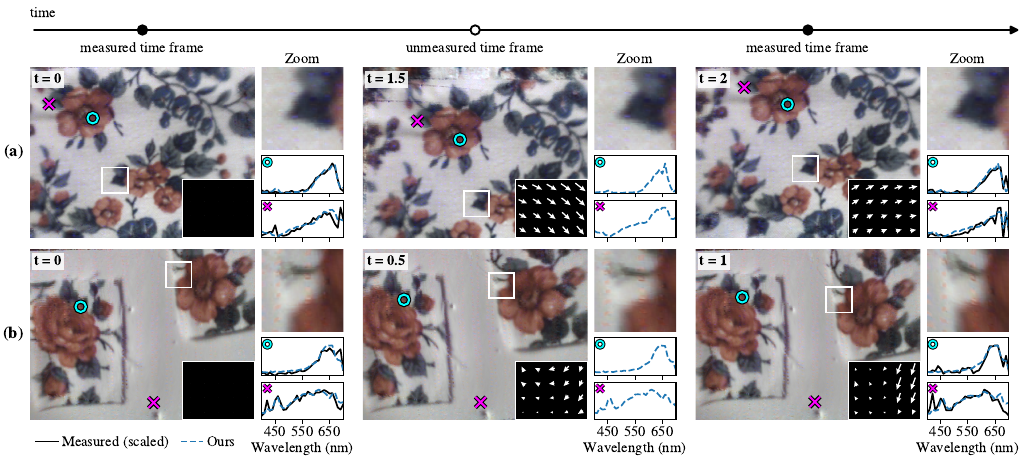}
\caption{\textbf{Additional real dynamic scene results.} Reconstruction results on two real dynamic scenes measured with our lab prototype dual-camera system. We show the motion kernel at the bottom right and the spectral profiles at different points in the image.}
\label{fig:dynamic_real_extra}
\end{figure*}

We show additional real results from our prototype dual-camera system with different kinds of deformable motion, Fig.~\ref{fig:dynamic_real_extra}. We show a coarse representation of the learned motion kernel at the bottom right of each frame. Fig.~\ref{fig:dynamic_real_extra}(a) shows an example where the entire scene is changing in different directions across time frames. Aside from a few artifacts along the borders, our network accurately reconstructs the scene. Fig.~\ref{fig:dynamic_real_extra}(b) shows a scene with two objects moving in opposite directions against a stationary white background. We note that our model works best when the scene has sufficient separation between objects moving in different directions. 

% {
%     \small
%     \bibliographystyle{ieeenat_fullname}
%     \bibliography{main}   % same .bib file as the main paper
% }
% {
%     \small
%     \bibliographystyle{ieeenat_fullname}
%     \bibliography{main}
% }

\end{document}